\ifdefined\ArchiveEdition
  \DocumentMetadata{lang=en-US,pdfversion=1.7,pdfstandard=A-2u,tagging=on}
\fi
\documentclass[11pt,letterpaper]{article}
\usepackage[margin=1in]{geometry}
\usepackage{lmodern,amssymb}
\newcommand{\PaperTitle}{Deterministic volume bounds for explicit polytopes by Gaussian least squares}
\newcommand{\PaperAuthor}{Karan Tandon}
\newcommand{\PaperDepartment}{Department of Computer Science}
\newcommand{\PaperUniversity}{Princeton University}
\newcommand{\PaperDate}{Working draft \textperiodcentered{} 10 December 2026}

\usepackage{mathtools,amsthm,booktabs}
\IfClassLoadedTF{acmart}{\theoremstyle{acmplain}}{\theoremstyle{plain}}
\newtheorem{papertheorem}{Theorem}
\newtheorem{paperlemma}[papertheorem]{Lemma}
\newtheorem{paperproposition}[papertheorem]{Proposition}
\theoremstyle{definition}
\newtheorem{paperalgorithm}{Algorithm}

\usepackage[hidelinks]{hyperref}
\hypersetup{pdftitle={\PaperTitle},pdfauthor={\PaperAuthor}}
\ifdefined\ArchiveEdition
  \tagpdfsetup{math/tex/AF=false,math/mathml/AF=false,math/alt/use=true}
\fi
\title{\textbf{\PaperTitle}}
\author{\textbf{\PaperAuthor}\\{\normalsize \PaperDepartment, \PaperUniversity}}
\date{\PaperDate}
\begin{document}
\maketitle
\begin{abstract}
\normalsize
We give a deterministic algorithm that encloses the volume of a rational polytope between two
positive rationals $V_-$ and $V_+$. The input consists of $m$ inequalities in dimension $d$ and
concentric inner and outer balls. At degree $k$ the algorithm guarantees
\[
\left(\frac{V_+}{V_-}\right)^{1/d}
\le C \left(1+\sqrt{\frac{\log(1+m/d)}{k}}\right).
\]
The bit complexity is polynomial in the input length and the number of monomials through degree
$3k$. Choosing $k$ of order $\log(1+m/d)$ bounds the interval ratio by a constant to the power
$d$. For $m=O(d\log d)$ this takes $d^{O(\log\log d)}$ times a polynomial in the input length.

The algorithm fits a polynomial map to a Gaussian vector by least squares. After Gaussian
averaging, we bound the mean square of the $d$ largest normalized row magnitudes. This controls
the total excess over the constraints and replaces $\log m$ by $\log(1+m/d)$ in the degree
bound. For determinant estimates we prove a matching lower bound under the same explicit coefficient budget. It holds even when a common
monotone, positively homogeneous rule combines records from different coordinate systems.

\end{abstract}
\clearpage
\section{Introduction}

Let $P=\{x \in \mathbb{R}^d : a_i^{\top} x\le b_i, 1\le i\le m\}$ be given by rational
inequalities in binary, with $d\ge 1$. The input also gives a rational point $x_0$ and positive rational radii
$r_0\le R_0$ with
\[
x_0+r_0 B_2^d \subseteq P \subseteq x_0+R_0 B_2^d .
\]
Here $B_2^d$ is the Euclidean unit ball. Both containments are promises. Write $\lvert P\rvert$
for Lebesgue volume and $L$ for the total input length. We use $\ln$ for natural logarithms and
$\log_2$ for binary ones.

\begin{papertheorem}[Volume bounds by degree]\label{thm:main}
For each integer $k\ge 1$ put
\[
h=\left\lceil\log_2 \left(1+\frac{m}{d}\right)\right\rceil, \quad
B=\left\lceil\sqrt{\frac{h}{k}}\right\rceil, \quad N=\binom{d+3k}{d} .
\]
In $\text{poly}(L,N)$ bit operations, a uniform deterministic algorithm returns positive rationals
satisfying
\[
V_{-}\le \lvert P\rvert \le V_{+}, \quad \left(\frac{V_{+}}{V_{-}}\right)^{\frac{1}{d}} \le 61440
B .
\]
\end{papertheorem}

The exponent in the running time is absolute. Larger $k$ allows a richer fit but increases the
number $N$ of monomials. A constant root ratio still allows an exponential error in volume.
The accompanying Lean proof checks Theorem~\ref{thm:main} for every promised input.
It follows a single machine from the original input bits to the two rational endpoints,
including the cost of constructing and solving each fit. Its main declaration is
\texttt{MainTheorem.full}.

\subsection{Choosing the degree}\label{sec:budget}

Write $T$ for bit complexity. In the first two rows of Table~\ref{tab:degree}, $p$ sets the time
budget $2^{O(p)}\text{poly}(L)$ and Equation~\eqref{eq:degree} gives the degree. The last row
sets the degree directly.

\begin{table}[htbp]
\caption{Approximation guarantees and running times for three parameter choices.}
\label{tab:degree}
\ifdefined\ArchiveEdition\tagpdfsetup{table/header-rows={1}}\fi
\begin{center}
\begin{tabular}{ccc}
\toprule
{\bfseries\boldmath Choice} & {\bfseries\boldmath $(V_{+} / V_{-})^{1 / d}$} & {\bfseries\boldmath
$T / \text{poly}(L)$} \\
\midrule
$p=1$ & $O(\sqrt{\log (2d)})$ & $O(1)$ \\
\addlinespace
$p=\lceil d / \log_2 (2d)\rceil$ & $O(\sqrt{\log \log (4d)})$ & $2^{O(d / \log (2d))}$ \\
\addlinespace
$k=h$ & $61440$ & $2^{O(h \log_2 (1+d / h))}$ \\
\bottomrule
\end{tabular}
\end{center}
\end{table}

\textbf{A constant base.} For $k=h$ we have $B=1$. The binomial theorem gives
\[
N \le \left(1+3\frac{h}{d}\right)^d \left(1+\frac{d}{3h}\right)^{3h} \le \exp (3h)
\left(1+\frac{d}{3h}\right)^{3h} .
\]
Indeed $(d+3h)^{d+3h}\ge N d^d (3h)^{3h}$ by retaining a single term. Since $\exp (3h)$ is
polynomial in $L$, we get a ratio at most $61440^d$ in time
\[
2^{O\left(h \log_2 \left(1+\frac{d}{h}\right)\right)} \text{poly}(L) .
\]
For instance, $m=O(d \log d)$ gives $h=O(\log \log d)$ and a factor $d^{O(\log \log d)}$ outside
the input polynomial. Since $d,m\le L$, this is at most $2^{O(\log^2 L)}$. If $h=o(d)$, the
exponent is $o(d)$ because $\ln (1+x) / x$ tends to zero as $x$ grows. If $h\ge d$, the cost is
polynomial in $L$.

\textbf{A time budget.} For an integer $1\le p\le d$ set
\begin{equation}\label{eq:degree}
W=p+\lceil\log_2 (m+1)\rceil, \quad l=\left\lceil\log_2 \left(2+\frac{d}{W}\right)\right\rceil,
\quad k=\left\lceil\frac{W}{l}\right\rceil.
\end{equation}
With this degree, Theorem~\ref{thm:main} gives the time and root ratio
\[
T=2^{O(p)} \text{poly}(L), \quad \left(\frac{V_{+}}{V_{-}}\right)^{\frac{1}{d}} \le C
\left(1+\sqrt{h \frac{l}{W}}\right)
\]
for an absolute $C$. To see this, boundedness gives $m\ge d+1$. With at most $d$ rows there would
be a common null direction or an invertible matrix whose left sides can all decrease together.
Thus $l\le W$ and $\frac{W}{l}\le k\le 2\frac{W}{l}$. Now
\[
\begin{aligned}
B & \le 1+\sqrt{h \frac{l}{W}} \le 1+\sqrt{l} , \\
 \log_2 N & \le 3k \log_2 \left(e\left(1+\frac{d}{3k}\right)\right)=O(k l)=O(W) .
\end{aligned}
\]
For the last line use $\frac{d}{k}\le l \frac{d}{W}$ and $\log_2 l\le l$. Finally $2^W\le
2^{p+1}(m+1)$. Since $h\le W$ and $W\ge p$, the root ratio is always $O\left(\sqrt{\log
\left(2+\frac{d}{p}\right)}\right)$. All ceilings use integer comparisons.

\textbf{Counting facets.} One may first discard redundant rows. Test each surviving inequality by
maximizing its left side over the others using rational linear programming. Delete it if its
maximum is at most its right side. Treat an unbounded objective as a reason to retain the row.
Deletion preserves $P$, and a witness that a row is necessary remains a witness after subsequent
deletions. For a full-dimensional polytope each row of an irredundant description supports a
distinct facet. The cost is polynomial in the original $L$. All the degree choices above can
therefore use the number of facets in place of $m$. Every row in the examples of
Section~\ref{sec:sharp} defines a facet.

\subsection{Why can we afford to miss a row?}

For a standard Gaussian $G$ the chance that every coordinate belongs to $[-1,1]$ is $\Pr (\lvert
G_1\rvert \le 1)^d$. The largest coordinate grows with dimension. Yet the average square of the
coordinates has expectation one. Even for a cube, enforcing every row can be expensive.

We give a point full weight inside a symmetric core of the polytope. Outside the core we
discount it according to how far it exceeds each slab. We need two estimates.

\begin{enumerate}
\item Widening the slabs independently at random shows that the total weight in space is at most a
constant to the power $d$ times the original volume, regardless of row count.
\item After Gaussian averaging, the mean square of the $d$ largest rows stays bounded with a noise
cost depending on $\frac{m}{d}$. Every remaining absolute row value is at most the root mean square of the largest $d$.
Once that quantity is below the cutoff, only the largest $d$ can contribute excess.
\end{enumerate}
The proof uses randomness to measure volume. The algorithm never samples a point.

\subsection{Why least squares?}

Imagine trying to place a Gaussian cloud inside the polytope. We may change its shape by a matrix
$A$. If we start with the outer radius in every direction, a single thin direction can leave
almost the entire cloud outside. Which directions should we shrink if we do not yet know the mass
inside?

We fit a polynomial map to the Gaussian input under constraints from the rows. The fit gives two
pieces of information.

\begin{enumerate}
\item \textbf{The fitted map} is useful when the error is small. Averaging controls the largest
rows together. A Gaussian shift then pays for the difference between the fitted map and the input.
\item \textbf{The residual} is useful when the error is large. Its linear part determines a
contraction that works for every candidate center. Reflecting the input in a hyperplane explains
why this contraction has the right sign.
\end{enumerate}
Section~\ref{sec:fit} gives the algorithm. Section~\ref{sec:rows} proves the two properties of the
row constraints. Section~\ref{sec:poor} analyzes the residual. Section~\ref{sec:mass} converts
both outcomes into the two volume bounds. Section~\ref{sec:implementation} accounts for all bit
operations, and Section~\ref{sec:limits} identifies the record's limitations.

\subsection{Prior work and the role of the input}

Dyer, Frieze and Kannan \cite{dfk} established a randomized polynomial-time algorithm for volume
approximation. Deterministic algorithms face a different constraint. The oracle lower bound of
Bárány and Füredi \cite{bf} concerns access to a body through queries. An explicit row list lets
us form matrices whose entries depend on the coefficients of each inequality, including
inequalities that a small set of membership queries might never encounter. We charge for every row.

Theorem 1.3 of Dadush and Vempala \cite{dv} gives a deterministic factor $2^{O(d)}$ in $2^{O(d)}$
oracle calls and arithmetic operations. For instance, if $m=d^2$, the choice $k=h$ gives the same
order of approximation in $2^{O(\log^2 d)} \text{poly}(L)$ bit time using the explicit list.

Barvinok and Rudelson \cite{br} estimate volume for an affine slice of the nonnegative orthant
with a factor exponential in its codimension. To compare parameters, discard zero rows and denote
the remaining row count by $m'$. If $M$ is the remaining row matrix, the slack map $x \mapsto b-M
x$ has rank $d$ by boundedness. Indeed a nonzero kernel direction would give a line in $P$. The
inner ball supplies a point with all slacks positive. The image of the ambient space is therefore
a $d$-dimensional affine space meeting the positive orthant. Its intersection with the nonnegative
orthant is the image of $P$. The two parameters of this representation are
\[
\text{codimension} = m'-d, \quad \text{intrinsic volume} = \sqrt{\det (M^{\top} M)} \lvert P\rvert .
\]
The volume multiplier is the product of the singular values of $M$. For $m'=d^2$ the codimension
is quadratic. For $m'=O(d)$ the orthant estimate already has a constant base and can be
preferable. Our guarantee is uniform over all row counts.

\textbf{The degree-one benchmark.} Send a maximum-volume inscribed ellipsoid of $P$ to the unit
ball. The normalized rows have length at most one when their right sides are scaled to one.
Imposing the opposite inequalities as well gives a symmetric subset of $P$. Ball and Pajor
\cite{bp}, Theorem 1, prove the Carl–Pajor and Gluskin lower bound $\frac{c}{\sqrt{1+\ln
\left(\frac{m}{d}\right)}}$ for the volume root of this subset. Ball's volume-ratio theorem
\cite{ball}, Theorem $1'$, bounds the volume of $P$ above by that of the regular simplex
circumscribing the unit ball, whose volume root is bounded by an absolute constant. Thus a maximal
inscribed ellipsoid already yields the order of the degree-one estimate. Approximating its volume
to a fixed factor preserves that order. Khachiyan and Todd \cite{kt} study this optimization for
an explicit polytope. Higher degrees improve the ellipsoid bound.

Deterministic estimates for structured families include the work of Gamarnik and Smedira \cite{gs}
on restricted independent set polytopes and of Narayanan and Srivastava \cite{ns} on Kostka
polytopes. The argument here requires no special combinatorial structure.

\section{One least-squares problem}\label{sec:fit}

Translate the given center to zero and keep the names $P$ and $b_i$ for the translated data.
Discard zero normals, whose inequalities are automatic. Keep $m$ as the original count. In
dimension one return the exact length by intersecting intervals. Henceforth $d\ge 2$.

\subsection{What to fit}

For $z \in P$ the symmetric core $K_z$ is the set of displacements $x$ such that both $z+x$ and
$z-x$ belong to $P$. Thus
\[
K_z=\{x : \lvert a_i^{\top} x\rvert \le \lambda_i (z) \text{ for every } i\}, \quad \lambda_i
(z)=b_i-a_i^{\top} z .
\]
For example, in $[0,1]$ the core at $\frac{1}{4}$ has radius $\frac{1}{4}$, while the core at
$\frac{1}{2}$ has radius $\frac{1}{2}$. We can choose the center as part of the fit.

Let $G$ be standard Gaussian in $\mathbb{R}^d$. Write $\lVert Y\rVert_2^2=\mathbb{E} \lVert
Y(G)\rVert^2$ and $\langle Y,Z\rangle=\mathbb{E}[Y(G)^{\top} Z(G)]$. We often write $G$ for the
identity map. A shape $A$ is an invertible matrix of positive determinant. We want $Y(G)$ close to
$G$, with $A Y(G)$ inside the dilated core $w^2 K_z$.

Choose a degree $k\ge 1$. At each step solve the following problem over $z \in P$ and odd vector
polynomials $Y$ of degree at most $k$.
\begin{equation}\label{eq:program}
\begin{aligned}
& \text{Minimize} \quad \lVert G-Y\rVert_2^2 \\
 & \text{subject to} \quad \lVert (a_i^{\top} A Y) q\rVert_2 \le 2 w^2 \lambda_i (z) \lVert
q\rVert_2 \\
 & \text{for every row } i \text{ and scalar polynomial } q \text{ with } \deg q\le 2k .
\end{aligned}
\end{equation}
If $A Y$ were in $w^2 K_z$ pointwise, the tests would hold even without the factor two. A
nonconstant polynomial cannot stay in a bounded set everywhere. The tests let us use polynomials
while controlling large values where a low-degree $q$ puts weight. A zero slack forces the row
polynomial to vanish by taking $q=1$.

The row tests have an equivalent formulation that depends only on $P$. By duality of the
Gaussian norm they hold precisely when
\begin{equation}\label{eq:allrows}
z + \frac{A \mathbb{E}[Y q v]}{2 w^2} \in P
\end{equation}
for all scalar polynomials $q,v$ of unit $L^2$ norm and degrees at most $2k,3k$ respectively.
Indeed the row product has degree at most $3k$, and both signs of $v$ are available. Thus every
valid inequality of $P$ automatically passes the test.

Each constraint bounds a norm of a linear function by an affine function. Thus the feasible pairs
form a closed convex set containing $(0,0)$. The minimum exists because we can restrict the
objective to at most $d$, the value at zero. This bounds $Y$ in a finite-dimensional space, and
$P$ is compact. The optimal map is unique by strict convexity, though its center may vary.

\subsection{How to read the error}\label{sec:rules}

At stage $j\ge 0$ put
\[
t=2^j, \quad w=8 \sqrt{t}, \quad \delta =w^{-6} .
\]
The algorithm uses only the rational quantity $w^2$ and its integer powers. Obtain a rational
feasible pair $(\hat{z},\hat{Y})$ whose squared error is at most $\delta^2$ above the minimum.
Section~\ref{sec:implementation} bounds the bit cost.

\textbf{Good fit.} If $\lVert G-\hat{Y}\rVert_2^2\le \frac{d}{4w^2}+\delta^2$, finish this stage.
A Gaussian average of the fitted map will justify the move to a smaller core.

\textbf{Poor fit.} Otherwise keep the part of the error that is linear in the input. For any
matrix $D$ put $\text{sym}(D)=\frac{D+D^{\top}}{2}$. Form
\[
\hat{H}=\text{sym}(\mathbb{E}[(G-\hat{Y}) G^{\top}]) .
\]
Round the entries symmetrically to the nearest multiples of $\frac{\delta }{d}$, breaking ties
downward. Call the rounded matrix $H_0$. The shape update is
\begin{equation}\label{eq:update}
F=\frac{H_0+2 \delta I}{\operatorname{tr}(H_0+2 \delta I)}, \quad A \leftarrow
A\left(I-\frac{F}{8}\right).
\end{equation}
Repeat at the same stage. The correction covers the optimization and rounding errors. We will
prove that $F$ is positive semidefinite with trace one. The next step uses only the rounded matrix.

A two-dimensional example explains why we keep the linear part. Suppose we fit $G$ by a linear map
whose first row has length at most $\frac{1}{3}$, with no restriction on the second row. Gaussian
least squares minimizes the sum of squared differences from the identity matrix, entry by entry.
Minimizing over the two rows separately gives
\[
Y(G)=\left(\frac{G_1}{3}, G_2\right), \quad G-Y(G)=\left(\frac{2 G_1}{3},0\right) .
\]
The residual singles out the first axis for contraction. Our actual constraints couple the output
coordinates. Reflecting the input will isolate one direction at a time while preserving every
test.

\subsection{The complete algorithm}\label{sec:run}

For each shape there are two useful ways to measure its size. Its determinant is easy to compute.
The probability of hitting a dilated core,
\[
Q(A,s)=\max_{z \in P} \Pr (A G \in s K_z),
\]
measures progress in the proof. The algorithm need not evaluate it.

Each stage tries to reduce the dilation fourfold. A good fit lets us do so by giving partial
weight to points that exceed some of the rows. On a poor fit the determinant falls and $Q(A,1)$ rises.

Why four? When $j$ increases by one, the allowance $w^2$ doubles. A second factor of two doubles
the cutoff for unusually large rows. The two factors make the total excess summable
(Section~\ref{sec:good}).

\begin{paperalgorithm}[Deterministic volume interval]\label{alg:alg}\leavevmode
\begin{enumerate}
\item Take $k,h,B$ from Theorem~\ref{thm:main}. Set
  \[
s_j=2^{12} B \cdot 4^j .
\]
  Start at $A=4R_0 I$. Take the least integer $J\ge 0$ with $4^J r_0\ge 32R_0 \sqrt{d}$.
\item Record $A_J=A$. For $j=J-1,\dots ,0$ solve Equation~\eqref{eq:program} to the precision in
Section~\ref{sec:rules}. On a poor fit apply Equation~\eqref{eq:update} and repeat at the same
stage. On a good fit record $A_j=A$ and continue to the next stage. If $J=0$ there are no fits.
\item Return the interval
  \[
\left[\frac{D}{(5120 B)^d}, 12^d D\right], \quad D=\max_{0\le j\le J} 4^{-j d} \det A_j .
\]
\end{enumerate}
The discount puts all records on a common scale. Neither the starting stage nor the fits use $B$.
It enters only when we turn $D$ into an interval. For fixed $k$ and ball promises, adding
redundant inequalities leaves the set of permissible runs unchanged by
Equation~\eqref{eq:allrows}.

\end{paperalgorithm}

\section{What the row tests guarantee}\label{sec:rows}

We use Equation~\eqref{eq:program} in two directions. A good fit gives polynomials that pass the
tests, and we need to control their maximum. To analyze a poor fit we start instead with bounded
functions and need polynomials that pass the tests. Both arguments use Gaussian averaging.

\subsection{Gaussian averaging}\label{sec:hermite}

For $0\le r\le 1$ use an independent standard Gaussian $Z$ to define
\[
(P_r f)(x)=\mathbb{E}_Z f(r x+\sqrt{1-r^2} Z).
\]

Use the probabilists’ Hermite polynomials, defined by
\[
\exp \left(t x-\frac{t^2}{2}\right)=\sum_{j\ge 0} H_j (x) \frac{t^j}{j!} .
\]
For a multi-index $\beta$ of nonnegative integers define
\[
H_{\beta} (x)=\prod_j H_{\beta_j} (x_j), \quad \beta ! = \prod_j (\beta_j!), \quad \lvert \beta
\rvert =\sum_j \beta_j .
\] The expected product of two generating functions in one standard normal variable, with
parameters $t$ and $v$, is $\exp (t v)$. Comparing coefficients and using independence gives
\[
\mathbb{E}[H_{\beta} (G) H_{\eta} (G)]=1_{\beta =\eta} \beta ! .
\]
These polynomials form a complete orthogonal system. Indeed, for a function $f$ in Gaussian $L^2$
orthogonal to all polynomials, every derivative at zero of $z \mapsto \mathbb{E}[f(G) \exp
(z^{\top} G)]$ vanishes. This function is entire by Cauchy–Schwarz and Gaussian exponential
moments. Evaluating at imaginary arguments and applying Fourier uniqueness gives $f=0$ almost
everywhere.

Write $f_l$ for the component in total degree $l$, and $\Pi_{\le j}$ for projection through degree
$j$. Averaging the generating function replaces $t$ by $r t$, so $P_r f=\sum_l r^l f_l$. For
example,
\[
P_r (x^3)= r^3 (x^3-3x)+3 r x .
\]
The linear part decays much more slowly. In particular, for an odd map $f$ the average $P_r f$ has
second norm at most $r \lVert f\rVert_2$.

Differentiation in coordinate $i$ lowers the normalized Hermite index by one and contributes a
factor $\sqrt{\beta_i}$. Orthogonality then gives
\begin{equation}\label{eq:energy}
\mathbb{E} \lVert \nabla f\rVert^2=\sum_{l\ge 1} l \lVert f_l\rVert_2^2 .
\end{equation}
For functions with square-integrable weak first derivatives, the same identity follows by taking
coefficients of the derivatives. Gaussian integration by parts moves the derivative to the test
polynomial as $x_i-\partial_i$, which raises the normalized index with coefficient
$\sqrt{\beta_i+1}$. Parseval then gives Equation~\eqref{eq:energy}. We use this for Lipschitz
functions and for smooth functions of polynomial growth with first derivatives of polynomial
growth.

In particular the variance is at most the gradient energy, degrees above $j$ cost at least $j+1$
per unit of squared norm, and a polynomial of degree at most $k$ has energy at most $k \lVert
f\rVert_2^2$.

\subsection{Choosing several rows before the last noise}\label{sec:choice}

For $1\le a\le n$ write $T_a (y)$ for the root mean square of the $a$ largest absolute entries of
$y \in \mathbb{R}^n$. Thus $T_1$ is the maximum. We will take $a$ proportional to the dimension.

\begin{paperlemma}[The largest rows after averaging]\label{lem:maximum}
Let $f_1,\dots ,f_n$ have degree at most $k\ge 1$. Suppose
\[
\lVert f_i q\rVert_2 \le 2 \lVert q\rVert_2 \quad (\deg q\le 2k)
\]
for each $i$. For $0\le r\le \frac{1}{4}$ we have
\[
r^2 \log_2 \left(\frac{n}{a}\right)\le \frac{k}{16} \quad \implies \quad \mathbb{E} T_a ((P_r
f)(G))^2\le 14 .
\]
\end{paperlemma}

\emph{Proof.} Draw independent standard Gaussians $X,Z$ and put $W=r X+\sqrt{1-r^2} Z$. Given $X$,
let $I(X)$ index the $a$ largest absolute entries of $(P_r f)(X)$, breaking ties by index.
Conditioning on $X$ and applying Jensen's inequality gives
\[
a \mathbb{E} T_a ((P_r f)(X))^2 \le \mathbb{E} \sum_{i \in I(X)} f_i (W)^2 \eqqcolon S .
\]
Assume $S\ge 4a$, since otherwise we are done. Given $W=w$, how likely is row $i$ to be selected?
Exchangeability of $(X,W)$ gives
\[
b_i (w)=(P_r 1_{E_i})(w), \quad E_i=\{x:i \in I(x)\} .
\]
Drop null events. The other $b_i$ are positive and sum to $a$, even though the events overlap. Put
\[
g_i=\sqrt{b_i} f_i, \quad S=\sum_i \lVert g_i\rVert_2^2 .
\]
The tests control the low degrees of $g_i$. Differentiating this product controls the higher degrees.

\subsubsection{The degrees seen by the tests}

For every $q$ of degree at most $2k$,
\[
\lvert \langle g_i,q\rangle\rvert = \lvert \langle\sqrt{b_i}, f_i q\rangle\rvert \le 2
\sqrt{\mathbb{E} b_i} \lVert q\rVert_2 .
\]
Take the supremum over unit $q$, then square and sum. Since the inclusion probabilities add to $a$,
\begin{equation}\label{eq:low}
\sum_i \lVert \Pi_{\le 2k} g_i\rVert_2^2 \le 4a .
\end{equation}

\subsubsection{The energy of the chosen polynomial}

For fixed $X=x$, apply Equation~\eqref{eq:energy} to each polynomial $z \mapsto f_i (r
x+\sqrt{1-r^2}z)$ with $i \in I(x)$. Sum and average over $X$. Its gradient in $z$ introduces the
factor $\sqrt{1-r^2}$. Hence
\[
\sum_i \mathbb{E} b_i \lVert \nabla f_i\rVert^2 =\mathbb{E} \sum_{i \in I(X)} \lVert \nabla f_i
(W)\rVert^2 \le \frac{k}{1-r^2} S .
\]
This is where the order of choosing and averaging matters. If the choice depended on $Z$, the
selected expression could cease to be a polynomial.

\subsubsection{The energy of the choice}

For fixed $w$, let $A_i$ denote the event $r w+\sqrt{1-r^2}Z \in E_i$. Differentiating the shifted
Gaussian density in the integral for $b_i$ gives
\[
\nabla \ln b_i (w) = \frac{r}{\sqrt{1-r^2}} \mathbb{E}[Z \mid A_i] .
\]
For a unit vector $v$ and $t>0$, Jensen and the Gaussian exponential moment give
\[
t v^{\top} \mathbb{E}[Z \mid A_i] \le \ln \mathbb{E}[\exp (t v^{\top} Z) \mid A_i] \le
\frac{t^2}{2}+\ln \left(\frac{1}{b_i}\right) .
\]
Divide by $t$, minimize and take the supremum in $v$. The conditional mean has squared norm at
most $2 \ln \left(\frac{1}{b_i}\right)$, also true for probability one. Thus
\[
\lVert \nabla \sqrt{b_i}\rVert^2 \le \frac{r^2}{2(1-r^2)} b_i \ln \left(\frac{1}{b_i}\right) .
\]
These derivatives are bounded, so Equation~\eqref{eq:energy} applies to $g_i$.

Rare selections can have large logarithms. We must average them with the extra weight $f_i^2$
because a row might be especially large when selected. Give pairs $(i,w)$ probability density
$\frac{b_i f_i^2}{S}$ with respect to counting measure times Gaussian measure. Jensen for $\ln$
under this law yields
\[
\frac{1}{S} \sum_i \mathbb{E} b_i f_i^2 \ln \left(\frac{1}{b_i}\right) \le \ln \left(\frac{\sum_i
\lVert f_i\rVert_2^2}{S}\right) \le \ln \left(\frac{n}{a}\right) .
\]
In the first step the factor $\frac{1}{b_i}$ cancels its own probability. The second uses the test
$q=1$ and $S\ge 4a$. This is where choosing $a$ rows saves a factor of $a$ inside the logarithm.

\subsubsection{Put the two costs together}

Apply the triangle inequality over indices and Gaussian inputs to the two terms of $\nabla g_i$.
We get
\[
\left(\sum_i \mathbb{E} \lVert \nabla g_i\rVert^2\right)^{\frac{1}{2}} \le \frac{\sqrt{k}+r
\sqrt{\frac{\ln \left(\frac{n}{a}\right)}{2}}}{\sqrt{1-r^2}} \sqrt{S} \le \sqrt{\frac{10k S}{7}} .
\]
Indeed $r \sqrt{\ln \left(\frac{n}{a}\right) / 2}\le \sqrt{k \ln (2) / 32}\le 3 \sqrt{k} / 20$ and
$\left(\frac{23}{20}\right)^2 / \left(\frac{15}{16}\right)<\frac{10}{7}$. Using
Equation~\eqref{eq:low} and charging at least $2k+1$ units of energy per unit of remaining squared
norm,
\[
S \le 4a + \frac{10k}{7(2k+1)} S \le 4a+\frac{5}{7} S .
\]
Therefore $S\le 14a$. $\square$

\subsection{Putting a bounded function through the tests}\label{sec:boundedsection}

To analyze a poor fit we need the reverse construction. How do we approximate a bounded function
while preserving all the tests?

\begin{paperlemma}[Smoothing before truncation]\label{lem:bounded}
For $\lvert h\rvert \le 1$, $0\le \sigma \le \frac{1}{8}$ and $k\ge 1$,
\[
\lVert (\Pi_{\le k} P_{\sigma} h) q\rVert_2 \le 2 \lVert q\rVert_2 \quad (\deg q\le 2k) .
\]
\end{paperlemma}

\emph{Proof.} If $f$ has pure Hermite degree $l\ge 1$, the generating function gives $(x^{\top}
\nabla -\Delta ) f=l f$, where $\Delta$ is the Laplacian. Multiply by $f^3$ and integrate by parts
under the Gaussian. This yields
\[
l \lVert f\rVert_4^4 =3 \mathbb{E} f^2 \lVert \nabla f\rVert^2 \le 3 \lVert f\rVert_4^2 \sum_i
\lVert \partial_i f\rVert_4^2 .
\]
Each derivative has pure degree $l-1$, and the sum of its squared second norms over coordinates is
$l \lVert f\rVert_2^2$. Starting with constant polynomials, induction gives
\[
\lVert f\rVert_4 \le 3^{\frac{l}{2}} \lVert f\rVert_2 \le 2^l \lVert f\rVert_2 .
\]
Indeed the induction bound on the displayed sum is $3^{l-1} l \lVert f\rVert_2^2$, and
cancellation proves the next case. For $f=0$ the bound is immediate.

Now let $\lvert h\rvert \le 1$. Averaging keeps $P_{\sigma} h$ bounded by one. Only its discarded
tail can cause a problem. Since $2\sigma \le \frac{1}{4}$, the preceding bound and $\lVert
h_l\rVert_2\le 1$ give
\[
\lVert (I-\Pi_{\le k})P_{\sigma} h\rVert_4 \le \sum_{l>k} 4^{-l} = \frac{1}{3 \cdot 4^k} .
\]
The series converges in $L^4$ to the same limit as in $L^2$. Applying the estimate to each degree
of $q$ gives, for $\deg q\le 2k$,
\[
\lVert q\rVert_4 \le \sum_{l=0}^{2k} 2^l \lVert q_l\rVert_2 \le 2 \cdot 4^k \lVert q\rVert_2 .
\]
The two powers of four cancel. By Hölder,
\[
\lVert (\Pi_{\le k} P_{\sigma} h) q\rVert_2 \le \left(1+\frac{2}{3}\right) \lVert q\rVert_2 \le 2
\lVert q\rVert_2 . \quad \square
\]

\section{What a poor fit tells us}\label{sec:poor}

Suppose the algorithm must contract the shape. Fix any full-dimensional core $K_z$. Write
$\Sigma_z$ for the covariance of a standard Gaussian conditioned on $A G \in K_z$. By symmetry it
is also the second moment. We want a contraction that increases the probability even at the
current maximizing center, which we do not know.

\begin{paperlemma}[A common contraction]\label{lem:contract}
Suppose the fit is poor. Then $F$ is positive semidefinite of trace one. For every
full-dimensional core,
\[
\operatorname{tr}(F \Sigma_z) \le \frac{33}{32w} .
\]
\end{paperlemma}

If a feasible map has a large linear part in some directions, the residual must have little
weight in those directions. We derive this restriction from least-squares optimality, then
construct a feasible comparison map for each core.

\subsection{The exact residual}\label{sec:reflection}

\emph{Proof of Lemma~\ref{lem:contract}.} Start with the exact minimizing map $Y$. Put
\[
R=G-Y, \quad H=\text{sym}(\mathbb{E}[R G^{\top}]) .
\]
For every feasible map $Z$, possibly with a different center, move from $Y$ a small distance
toward $Z$. Convexity makes the segment feasible. The squared error cannot decrease to first
order, so
\begin{equation}\label{eq:optimal}
\langle R,Z-Y\rangle\le 0 .
\end{equation}
Testing $Z=0$ immediately bounds the total error,
\[
\lVert R\rVert_2^2 \le \langle R,G\rangle= \operatorname{tr} H .
\]

\textbf{Why is the matrix positive?} Fix a unit vector $v$ and reflect the input across the
perpendicular hyperplane by $S=I-2v v^{\top}$. The map $Y(S G)$ is feasible at the same center.
Reflection preserves Gaussian measure, and $q(SG)$ has the same degree and norm as $q(G)$.

Write $S Y$ for the map $G\mapsto Y(SG)$, so that $S$ acts as an isometry on the space of
square-integrable maps. Optimality gives $\langle R,Y-SY\rangle\ge 0$. In the reflected direction
the residual satisfies
\[
\langle R,G-SG\rangle
  = \tfrac12\lVert R-SR\rVert_2^2+\langle R,Y-SY\rangle .
\]
Indeed $G=R+Y$, and $\lVert SR\rVert_2=\lVert R\rVert_2$ gives
$\langle R,R-SR\rangle=\tfrac12\lVert R-SR\rVert_2^2$. Both terms on the right are nonnegative.
Since $G-SG=2vv^{\top}G$, this proves $v^{\top}Hv\ge 0$.

For the upper bound, reflection is its own inverse, so
\[
\langle Y,G-SG\rangle=\langle G,Y-SY\rangle
  =\langle R,Y-SY\rangle+\tfrac12\lVert Y-SY\rVert_2^2\ge 0 .
\]
Finally $\langle G,vv^{\top}G\rangle=1$ gives $v^{\top}Hv\le 1$.

\subsection{How a feasible map constrains the residual}\label{sec:round}

Because the fit is poor, subtracting the optimization tolerance gives
\[
\operatorname{tr} H \ge \lVert R\rVert_2^2 > \frac{d}{4w^2} .
\]
Suppose a feasible map at any center has the form
\[
Z=w C G + E, \quad C=C^{\top}, \quad \lVert E\rVert_2\le \frac{\sqrt{d}}{2w} .
\]
The error term is smaller than the residual. This is the reason for the cutoff between good and
poor fits. By Equation~\eqref{eq:optimal},
\[
\begin{aligned}
w \operatorname{tr}(H C) & = \langle R,Z\rangle- \langle R,E\rangle\\
 & \le \langle R,Y\rangle+ \lVert R\rVert_2 \lVert E\rVert_2 \\
 & = \operatorname{tr} H - \lVert R\rVert_2^2 + \lVert R\rVert_2 \lVert E\rVert_2 \\
 & \le \operatorname{tr} H .
\end{aligned}
\]
Symmetry of $C$ gives the first equality. In the third line we used $Y=G-R$.

\textbf{Passing to the computed matrix.} Expand the squared error at $Y$ and apply
Equation~\eqref{eq:optimal} to $\hat{Y}$. This gives
\[
\lVert \hat{Y}-Y\rVert_2^2 \le \lVert G-\hat{Y}\rVert_2^2-\lVert R\rVert_2^2 \le \delta^2 .
\]
Taking the linear part and symmetrizing can only decrease the Frobenius error. Rounding adds at
most $\delta$ in that norm, so $\lVert H_0-H\rVert_{\text{op}}\le 2\delta$. Hence
\[
H \preccurlyeq H_0+2\delta I \preccurlyeq H+4\delta I .
\]
The middle matrix has positive trace. Dividing by its trace gives $F$. For every $0 \preccurlyeq C
\preccurlyeq I$ admitting the comparison above, we obtain
\begin{equation}\label{eq:comparison}
\operatorname{tr}(F C) \le \frac{1}{w} + \frac{4 \delta d}{\operatorname{tr} H} \le \frac{1}{w} +
\frac{16}{w^4} \le \frac{33}{32w} .
\end{equation}
The last step uses $w\ge 8$.

\subsection{A comparison map for every core}\label{sec:transport}

The manuscript uses a transport map to construct the comparison. The Lean proof obtains
the same moment bounds by proving the symmetric compact-set case of Hargé's Gaussian convex
comparison~\cite{harge} and selecting a core-valued map with those moments.

Fix $L=A^{-1} K_z$ with interior. We need a map into $L$ that retains enough of the Gaussian input
in each direction. Caffarelli's contraction theorem, in the form of Fathi, Gozlan and Prod’homme
\cite{fgp}, Theorem 1, gives a $1$-Lipschitz convex gradient $U_0$ carrying Gaussian measure to
its restriction to $L$, normalized to mass one. The source has finite second moment and zero
relative potential. The target's relative potential is constant on $L$, with value $\ln \Pr (G \in
L)$, and $+\infty$ off $L$. It is therefore convex.

The derivative of $U_0$ is symmetric with eigenvalues in $[0,1]$ almost everywhere. Apply the
variance bound in Equation~\eqref{eq:energy} to each scalar projection, then integrate by parts,
\[
\Sigma_z \preccurlyeq \mathbb{E}[(D U_0)^2] \preccurlyeq \mathbb{E}[D U_0] = \mathbb{E}[U_0
G^{\top}] \eqqcolon C \preccurlyeq I .
\]
Taking the odd part $U(x)=\frac{U_0 (x)-U_0 (-x)}{2}$ keeps the image in $L$ almost surely and
preserves $C$. It can only decrease the squared norm. Since the target has mean zero, $\lVert
U\rVert_2^2\le \operatorname{tr} \Sigma_z$.

Subtracting the linear part $C G$ from $U$ leaves an orthogonal remainder. Its energy satisfies
\[
\begin{aligned}
\lVert U-C G\rVert_2^2 & \le \operatorname{tr} \Sigma_z - \operatorname{tr}(C^2) \\
 & \le \operatorname{tr}(C-C^2) \le \frac{d}{4} .
\end{aligned}
\]
Indeed $x-x^2\le \frac{1}{4}$ on $[0,1]$.

Now smooth and truncate,
\[
Z=w^2 \Pi_{\le k} P_{\frac{1}{w}} U .
\]
For every row apply Lemma~\ref{lem:bounded} to $h=\frac{a_i^{\top} A U}{\lambda_i(z)}$. The slack
is positive and $\lvert h\rvert \le 1$, so $Z$ is feasible. Its linear part is $w C G$. The
remaining degrees are at least three by oddness. After smoothing and rescaling their norm is at
most
\[
w^2 w^{-3} \lVert U-C G\rVert_2 \le \frac{\sqrt{d}}{2w} .
\]
Thus Equation~\eqref{eq:comparison} applies. Since $F \succcurlyeq 0$ and $\Sigma_z \preccurlyeq
C$, this proves Lemma~\ref{lem:contract}. $\square$

\section{From the fit to volume}\label{sec:mass}

We track two quantities. At scale one the probability $Q(A,1)$ of hitting a core cannot grow past
one. This caps the total contraction and gives our upper endpoint. For the lower endpoint we also
count near misses, discounting each point according to how far it exceeds the rows.

\subsection{How much volume do near misses add?}\label{sec:excess}

Write $x_{+}=\max (x, 0)$. At center $z \in P$, assign each displacement $x$ a cost $L_z(x)$ and a
weight $g_z(x)$,
\[
L_z (x)=\sum_i \left(\frac{\lvert a_i^{\top} x\rvert }{\lambda_i(z)}-1\right)_{+}, \quad g_z
(x)=\exp (-4 L_z (x)) .
\]
At zero slack the summand is zero for a zero numerator and infinite otherwise. The weight equals
one on $K_z$. Outside, each violated row adds only its relative excess.

\begin{paperlemma}[Integrating the excess]\label{lem:integrate}
\[
\int_{\mathbb{R}^d} g_z (x) \,\,\mathrm{d} x \le \left(\frac{5}{4}\right)^d \lvert K_z\rvert .
\]
\end{paperlemma}

\emph{Proof.} A zero normal contributes no cost and may be discarded. If a remaining slack vanishes,
the weight is supported on the hyperplane perpendicular to its normal. Otherwise widen slab
$i$ by multiplying its half-width by $1+E_i$, where the $E_i$ are independent exponential
variables of mean $\frac{1}{4}$. Thus $g_z (x)$ is the probability that every widened slab contains
$x$. Integrating over $x$ gives the expected volume of their intersection.

With the other widths fixed, volume is concave in any one half-width. To see this, slice the other
slabs perpendicular to the remaining normal. Each section is bounded because the full set of
normals spans the space. Section volume is even and nonincreasing away from zero by
Brunn–Minkowski. Increasing the width therefore adds volume at a decreasing rate. Apply Jensen one
width at a time. Replacing all the multipliers by their mean $\frac{5}{4}$ proves the claim.
$\square$

At a midpoint the weight is at least the product of the two endpoint weights. For $z,z' \in P$,
\begin{equation}\label{eq:midpoint}
g_{\frac{z+z'}{2}}\left(\frac{x+y}{2}\right) \ge g_z (x) g_{z'}(y) .
\end{equation}
Indeed the ratio in each row at the midpoint is at most the larger endpoint ratio, since both
slacks and numerators add, the latter up to the triangle inequality. Its excess is at most the sum
of the two excesses. Our zero-slack convention gives the same inequality.

At the moving scale we track
\[
M(A,s)=\sup_{z \in P} \mathbb{E} g_z \left(A \frac{G}{s}\right) .
\]
Only the proof uses the random widths and expectations.

\subsection{What shifting a Gaussian costs}\label{sec:shift}

For a standard Gaussian $Z$, a convex body $C=-C$ and a fixed vector $v$,
\begin{equation}\label{eq:sandwich}
\exp \left(-\frac{\lVert v\rVert^2}{2}\right) \le \frac{\Pr (Z+v \in C)}{\Pr (Z \in C)} \le 1 .
\end{equation}
The left inequality pays for the fit error. The right inequality removes the independent noise.

For the lower bound divide the shifted density by the original density and condition on $Z \in C$.
The ratio of probabilities is
\[
\exp \left(-\frac{\lVert v\rVert^2}{2}\right) \mathbb{E}[\exp (v^{\top} Z) \mid Z \in C] .
\]
The conditional mean vanishes by symmetry, so Jensen bounds the expectation below by one.

For the upper bound, first replace Gaussian density by the indicator of a centered ball $B'$. The
sets $B' \cap (C+v)$ and $B' \cap (C-v)$ are reflections of one another. Their midpoint set lies
in $B' \cap C$. By Brunn–Minkowski the latter has at least their common volume. Integrating over
the balls where the Gaussian density exceeds a given level proves the upper bound.

Both inequalities also hold for ratios of expected weights $g_z$ under an invertible linear change
of variables, when the denominator is positive. Indeed every positive superlevel set is symmetric
and convex. Integrate the inequalities for these sets over the level.

\subsection{A good fit transfers mass}\label{sec:good}

\begin{paperlemma}[Change of scale]\label{lem:scale}
A good fit at stage $j$, with $t=2^j$, implies
\[
M(A,s_j)\ge \exp (-\eta_j) M(A,4s_j), \quad \eta_j=\frac{7}{25 t^2}+\frac{4d}{25 t}+\frac{7d}{25
t^2} .
\]
\end{paperlemma}

\emph{Proof.} Put $s=s_j$ and $\rho =\frac{1}{4B}$. Average the fitted map and restore the scale
of its linear part,
\[
X=\frac{P_{\rho} \hat{Y}}{\rho } .
\]
Since $G-\hat{Y}$ is odd and $P_{\rho} G=\rho G$, Section~\ref{sec:hermite} gives
\[
\lVert G-X\rVert_2^2\le \lVert G-\hat{Y}\rVert_2^2\le \frac{d}{4w^2}+\delta^2 .
\]

\textbf{Pay for the largest rows.} Normalize the fitted rows with positive slack by
\[
f_i=\frac{a_i^{\top} A \hat{Y}}{w^2 \lambda_i (\hat{z})} .
\]
Put zero for the remaining rows, including any discarded zero normals. The tests in
Lemma~\ref{lem:maximum} hold by Equation~\eqref{eq:program}. Take $a=d$, possible since $m\ge
d+1$. As $\rho^2 \log_2 \left(\frac{m}{d}\right)\le \frac{h}{16 B^2}\le \frac{k}{16}$, we get
\[
U=(P_{\rho} f)(G), \quad T=T_d (U), \quad \mathbb{E} T^2\le 14 .
\]

On $E=\{T\le 8t\}$ at most $d$ entries can exceed $8t$ in magnitude. This threshold explains the
choice $s=2^{12} B t^2$, since $w^2 \frac{8t}{\rho }=\frac{s}{2}$. The normalized displacements of
$2 A \frac{X}{s}$ are exactly $\frac{\lvert U_i\rvert }{8t}$ for positive slacks. Zero slacks
contribute nothing by Equation~\eqref{eq:program}. Using $(x-1)_{+}\le \frac{x^2}{4}$ on the
largest $d$ entries gives, on $E$,
\[
L_{\hat{z}}\left(2 A \frac{X}{s}\right) \le \frac{d T^2}{256 t^2} .
\]
Markov gives $q=\Pr (E)\ge 1-\frac{7}{32 t^2}\ge \frac{25}{32}$.

\textbf{Pay for the displacement.} Fix any interior center $z$. Take $Z$ independent of $G$,
$b=\frac{1}{8}$ and $a=\sqrt{1-b^2}$. The vector
\[
a G+b Z=a X+b(Z+v), \quad v=\left(\frac{a}{b}\right)(G-X)
\]
is standard Gaussian. Applying $A/s$ to the right side gives the midpoint of
$2a A \frac{X}{s}$ and $\frac{A(Z+v)}{4s}$. Use Equation~\eqref{eq:midpoint} at the fixed center
$\frac{\hat{z}+z}{2}$. Conditioning on $G$ fixes the shift. By Equation~\eqref{eq:sandwich} its
cost in the second weight is at most $\frac{\lVert v\rVert^2}{2}$ in the logarithm. Since $a\le
1$,
\[
M(A,s) \ge \mathbb{E} g_z \left(A \frac{Z}{4s}\right) \cdot \mathbb{E}\left[1_E \exp
\left(-4L_{\hat{z}}\left(2 A \frac{X}{s}\right)-\frac{63}{2} \lVert G-X\rVert^2\right)\right] .
\]
Take the supremum over $z$ (boundary centers have weight zero almost surely). Jensen conditional
on $E$ bounds the log loss by the sum of three terms,
\[
\begin{aligned}
-\ln q & \le \frac{1-q}{q} \le \frac{7}{25t^2} , \\
 \frac{63}{2q} \lVert G-X\rVert_2^2 & \le \frac{8d}{q w^2} \le \frac{4d}{25t} , \\
 \frac{4}{q} \mathbb{E}\left[1_E L_{\hat{z}}\left(2 A \frac{X}{s}\right)\right] & \le
\frac{14d}{64 q t^2} \le \frac{7d}{25t^2} .
\end{aligned}
\]
The second line uses $\delta =w^{-6}$ and $w^2=64t$. This proves Lemma~\ref{lem:scale}. $\square$

\subsection{A poor fit increases probability}\label{sec:cost}

Let $T=I-\frac{F}{8}$ as in Equation~\eqref{eq:update}. Its eigenvalues lie in
$\left[\frac{7}{8},1\right]$, so the determinant stays positive and $\lVert A\rVert_{\text{op}}\le
4R_0$ throughout. Define the drop in log determinant by $v=-\ln \det T$. For $0\le x\le 1$,
convexity gives $\left(1-\frac{x}{8}\right)^{-2}-1\le \left(\frac{15}{49}\right)x$. Comparing
eigenvalues gives
\[
v\ge \operatorname{tr}\frac{F}{8}=\frac{1}{8}, \quad 0 \preccurlyeq T^{-2}-I \preccurlyeq
\left(\frac{5}{16}\right) F .
\]

\textbf{At every scale.} Add independent Gaussian noise of covariance $I-T^2$ to $T G$ to recover
a standard Gaussian. For a fixed noise value $\eta$, the weight at $\frac{A(T G+\eta )}{s}$ is the
weight at $A T \frac{G}{s}$ with a shift of $T^{-1}\eta$ in the input. By
Equation~\eqref{eq:sandwich} the shift can only decrease its expectation. Average over the noise
and take the supremum over centers to get $M(A T,s)\ge M(A,s)$.

\textbf{At scale one.} We get a stronger estimate. Shrinking the determinant multiplies the
density at zero by $\exp (v)$. The only loss comes from the faster decay of the density away from
zero.

We will need this calculation for two choices of weight. For a measurable $0\le g\le 1$ put
\[
q_g (A)=\mathbb{E} g(A G), \quad M_g= \frac{\mathbb{E}[G G^{\top} g(A G)]}{q_g (A)}
\]
whenever $q_g (A)>0$. Denote expectation after weighting and normalizing by $\mathbb{E}_g$.
Changing variables from $G$ to $T G$ in $q_g (A T)$ gives
\[
\frac{q_g (A T)}{q_g (A)} = \exp (v) \mathbb{E}_g \exp \left(-\frac{G^{\top} (T^{-2}-I)
G}{2}\right) .
\]
Jensen and the matrix bound above give
\begin{equation}\label{eq:weighted}
\ln \left(\frac{q_g (A T)}{q_g (A)}\right) \ge v - \frac{5}{32} \operatorname{tr}(F M_g) .
\end{equation}

Take $g$ to be the indicator of a maximizing core at scale one for the old shape. A maximizer
exists by compactness and dominated convergence off the row hyperplanes. The inner ball ensures
positive probability. Then $M_g=\Sigma_z$. The new shape can use that same center. By
Lemma~\ref{lem:contract},
\[
\frac{5}{32} \operatorname{tr}(F \Sigma_z) \le \frac{5}{32} \cdot \frac{33}{32 w} \le \beta_j v,
\quad \beta_j=\frac{1}{6 \sqrt{t}} ,
\]
since $w=8 \sqrt{t}$ and $v\ge \frac{1}{8}$. Thus
\begin{equation}\label{eq:gain}
\ln \left(\frac{Q(A T,1)}{Q(A,1)}\right) \ge (1-\beta_j) v .
\end{equation}

\subsection{Reading the volume from the records}\label{sec:records}

\textbf{Lower endpoint.} Initially $M(A_J,s_J)\ge \frac{63}{64}$ by the inner ball, $\mathbb{E}
\lVert G\rVert^2=d$ and $s_J r_0\ge 32 R_0 \sqrt{d}$. Contractions preserve mass at a fixed scale.
Summing the losses in Lemma~\ref{lem:scale} gives
\[
\begin{aligned}
-\ln M(A_j,s_j) & \le \ln \left(\frac{64}{63}\right)+ \sum_{i\ge 0} \eta_i \\
 & \le \frac{1}{63} + \frac{28}{75} + \frac{8d}{25} + \frac{28d}{75} \le \frac{9d}{10} .
\end{aligned}
\]
Since $\exp \left(\frac{9}{10}\right)<\sqrt{2\pi }$, the mass is at least $(2\pi
)^{-\frac{d}{2}}$. Bound the density by its maximum and use Lemma~\ref{lem:integrate} and $z+K_z
\subseteq P$,
\[
(2\pi )^{-\frac{d}{2}} \le M(A_j,s_j) \le \frac{\left(5\frac{s_j}{4}\right)^d \lvert P\rvert
}{(2\pi )^{\frac{d}{2}} \det A_j} .
\]
Cancel the Gaussian constant and take the best record. We obtain $D\le (5 \cdot 2^{10} B)^d \lvert
P\rvert$.

\textbf{Upper endpoint.} We first need some probability at scale one. Some core has volume at
least $2^{-d} \lvert P\rvert$. Indeed $(z,x) \mapsto (z+x,z-x)$ takes the pairs $z \in P$, $x \in
K_z$ bijectively onto $P \times P$ with absolute determinant $2^d$. Thus
\[
\int_P \lvert K_z\rvert \,\,\mathrm{d} z = 2^{-d} \lvert P\rvert^2 .
\]
Each displacement $x$ is a half difference of points in $P$, so $\lVert x\rVert \le R_0$. On the
largest core the exponential factor in the initial density is at least $\exp
\left(-\frac{1}{32}\right)$. Hence
\begin{equation}\label{eq:initial}
Q(A_J,1) \ge \frac{\exp \left(-\frac{1}{32}\right) \lvert P\rvert }{2^d (2 \pi )^{\frac{d}{2}}
\det A_J} \ge \frac{\lvert P\rvert }{\left(\frac{21}{4}\right)^d \det A_J} .
\end{equation}
The last inequality uses $d\ge 2$. Every poor step adds at least $\frac{5}{48}$ to $\ln Q(A,1)$ by
Equation~\eqref{eq:gain}. Since this quantity is bounded above by zero, only finitely many poor
steps are possible.

\textbf{One calculation for all the records.} Write $a_j=\ln \det A_j$. We use only that a
positive quantity $q(A)\le 1$ starts at $q(A_J)\ge \frac{V}{\left(\frac{21}{4}\right)^d \det A_J}$
and satisfies Equation~\eqref{eq:gain} in place of $Q(A,1)$. Here $V=\lvert P\rvert$ and
$q(A)=Q(A,1)$. At stage $j$ the determinant drops by $a_{j+1}-a_j$ on the log scale. Summing
Equation~\eqref{eq:gain} gives
\[
0 \ge \ln \left(\frac{V}{\left(\frac{21}{4}\right)^d}\right) - a_J + \sum_{j=0}^{J-1}
(1-\beta_j)(a_{j+1}-a_j) .
\]
The unweighted differences sum to $a_J-a_0$. Cancel $a_J$ to obtain
\[
\ln \left(\frac{V}{\left(\frac{21}{4}\right)^d}\right) \le a_0+\sum_{j=0}^{J-1} \beta_j
(a_{j+1}-a_j) .
\]
The right side is a weighted average of the $a_j$. When $J>0$ the weights are $1-\beta_0$, then
$\beta_{j-1}-\beta_j$, and finally $\beta_{J-1}$. They are nonnegative and sum to one. When $J=0$
only $a_0$ remains.

We may therefore substitute the upper bounds $a_j\le \ln D+j d \ln 4$ into this average.
Consecutive bounds differ by $d \ln 4$, giving
\[
\ln \left(\frac{V}{\left(\frac{21}{4}\right)^d}\right) \le \ln D + d \ln 4 \sum_{j\ge 0} \beta_j
\le \ln D + \frac{7}{12} d \ln 4 .
\]
We used $\sum_{j\ge 0} \beta_j=\frac{2+\sqrt{2}}{6}\le \frac{7}{12}$. Since
$\left(\frac{21}{4}\right) \cdot 4^{\frac{7}{12}}<12$, we conclude
\begin{equation}\label{eq:account}
V\le 12^d D .
\end{equation}
This proves the upper endpoint. Section~\ref{sec:limits} uses this calculation to test the record’s
sharpness.

\section{Bit complexity}\label{sec:implementation}

\emph{Proof of Theorem~\ref{thm:main}.} It remains to implement one fit and to bound the cost of
the entire sequence.

\subsection{One rational semidefinite program}

For computation use ordinary monomials. Let $D_l$ be their Gaussian Gram matrix through degree
$l$. Its entry at $\alpha ,\beta$ is the product of the moments of orders $\alpha_i+\beta_i$. Odd
moments vanish and the moment of order $2n$ is $1 \cdot 3 \dots (2n-1)$, with empty product one.
Thus $D_l$ is rational. It is positive definite because every nonzero polynomial has positive
squared Gaussian norm.

Let $T_i$ carry the coefficient column of $q$ through degree $2k$ to that of $(a_i^{\top} A Y) q$
through degree $3k$, by ordinary multiplication. Write $c_i=2 w^2 \lambda_i (z)$. The row test in
Equation~\eqref{eq:program} is equivalent to
\[
\begin{pmatrix}c_i D_{2k} & T_i^{\top} \\ T_i & c_i D_{3k}^{-1}\end{pmatrix} \succcurlyeq 0 .
\]
For $c_i>0$ the Schur complement gives $T_i^{\top} D_{3k} T_i \preccurlyeq c_i^2 D_{2k}$. At zero
slack reversing one block of a test vector forces $T_i=0$. A negative slack is excluded by the
diagonal, so the tests already impose $z \in P$.

Stack the coefficient columns of $G-Y$ in a vector $y$, retaining only odd degrees. Let $M$
consist of $d$ diagonal copies of the corresponding restriction of $D_k$. Minimize $\tau$ subject to
the row blocks and the following two inequalities.
\[
\begin{pmatrix}\tau & y^{\top} \\ y & M^{-1}\end{pmatrix} \succcurlyeq 0, \quad 2d-\tau \ge 0 .
\]
These constraints say $\lVert G-Y\rVert_2^2\le \tau \le 2d$. The cap leaves the minimum unchanged
since zero is feasible with error $d$. At the optimum $\tau$ equals the squared error. Thus an
additive guarantee for $\tau$ also bounds the error of the returned map above the minimum.

\subsection{Why polynomial precision is enough}

Use the rational semidefinite optimization theorem of Grötschel, Lovász and Schrijver in the form
of de Klerk and Vallentin \cite{dkv}, Theorem 1.1. For a positive semidefinite matrix subject to
rational affine equations, it suffices to supply a rational feasible center and inner and outer
Frobenius radii in the affine space. The theorem returns a rational feasible matrix within
additive objective error $\varepsilon$ in time polynomial in the data size, matrix order, equation
count, $\log \left(\frac{R}{r}\right)$ and $\log \left(\frac{1}{\varepsilon }\right)$ for radii
$r,R$.

The Lean proof implements this optimization step with a rounded rational ellipsoid method.
The machine constructs each separator from the blocks. The proof counts all of its binary steps.

Assemble all blocks, including $2d-\tau$, into a single block diagonal matrix $X$. Its affine
parameterization by $z,Y,\tau$ can be converted into equations by rational elimination. This
recovers parameters from any solution as well. The objective is a single matrix entry.

\textbf{Inner radius.} Set $z=0$, $Y=0$ and $\tau =\frac{3d}{2}$. All row slacks are positive. The
objective block has Schur complement $\frac{d}{2}$. Hence the resulting $X_0$ is positive
definite. A valid radius is
\[
r=\left(1+\sum_{a,b} \lvert (X_0^{-1})_{a b}\rvert \right)^{-1} ,
\]
since it is at most the smallest eigenvalue of $X_0$.

\textbf{Outer radius.} For positive semidefinite matrices the Frobenius norm is at most the trace.
The trace of the objective block plus its scalar cap is constant. The trace of each row block is
proportional to its slack. Replacing each $\lambda_i (z)$ in the total trace by $b_i+R_0 \lVert
a_i\rVert_1$ gives a rational upper bound $U$. Thus $R=1+2U$ suffices about $X_0$.

All matrices have dimensions polynomial in $L$ and $N=\binom{d+3k}{d}$. Since $k\le N$, the cost
of generating the monomials is polynomial in these same parameters. The moments need $O(k \log
(2k))$ bits. Inverses and eliminations have polynomial bit lengths by bounds on minors after
clearing denominators. This also bounds the encoding lengths of the radii. The fit uses the
rational data $A,w^2$, and $\varepsilon =\delta^2=w^{-12}$ requires only $O(j+1)$ precision bits.

\subsection{Why bit lengths do not compound}

The rounded entries of $H_0$ are multiples of $\frac{\delta }{d}$ and bounded in magnitude by two
by Section~\ref{sec:reflection} and Section~\ref{sec:round}. The linear coefficient of the
residual is computed by the same Gaussian moments used for $D_l$. Thus the rational update $F$
after trace normalization has a common denominator of bit length $O(j+\log (2d))$, independent of
the optimizer’s output length. Indeed the integer entries after clearing $\frac{\delta }{d}$ are
divided by their integer trace.

If $A=\frac{A'}{a}$ and $F=\frac{F'}{b}$ use common positive denominators, then
\[
A\left(I-\frac{F}{8}\right)=\frac{A'(8b I-F')}{8a b} .
\]
Denominator lengths add, and $\lVert A\rVert_{\text{op}}\le 4R_0$ bounds the numerator lengths
accordingly.

\textbf{Number of fits.} There are $J=O\left(1+\log \left(\frac{R_0}{r_0}\right)+\log d\right)$
good fits. For poor fits we can use the total possible increase of $\ln Q(A,1)$.
Equations~\eqref{eq:gain} and~\eqref{eq:initial} bound their number by
\[
\frac{48}{5} \ln \left(\frac{(21 R_0)^d}{\lvert P\rvert }\right)=O\left(d\left(1+\log
\left(\frac{R_0}{r_0}\right)+\log d\right)\right) .
\]
For the last step the inner ball contains a cube of side $\frac{r_0}{\sqrt{d}}$. Both counts are
polynomial in $L$. Thus the complete calculation including the rational endpoints costs
polynomially many bit operations in $L,N$. All stage comparisons use rational arithmetic, squaring
the positive quantities in the test for $J$. This proves Theorem~\ref{thm:main}. $\square$

\section{What a determinant record measures}\label{sec:limits}

Could a more convenient coordinate system, extra inequalities or a better choice of degree remove
the loss? We first bound the record from both sides using only containment. We then construct two
bodies for which these bounds point in opposite directions.

\subsection{Two comparisons that survive changes of coordinates}\label{sec:compare}

After a change of variables $x \mapsto H x+c$, divide the resulting record by $\lvert \det
H\rvert$. Write $D$ for the value in the original volume units. The bounds hold for every permitted
run, under any invertible affine change of variables, any valid ball promises and any equivalent
row description.

\begin{paperproposition}[Inner ellipsoids and outer polytopes]\label{prop:bounds}
Suppose $z+S B_2^d \subseteq P \subseteq Q$, with $S$ nonsingular and $Q$ a bounded polytope given
by $n$ rows. Define $B_n=\left\lceil\sqrt{\frac{\left\lceil\log_2
\left(1+\frac{n}{d}\right)\right\rceil}{k}}\right\rceil$. Then
\[
\frac{(\lvert \det S\rvert )^{\frac{1}{d}}}{12 \sqrt{k}} \le D^{\frac{1}{d}} \le 5120 B_n \lvert
Q\rvert^{\frac{1}{d}} .
\]
\end{paperproposition}

\emph{Proof.} We work in the chosen chart because pulling back scales all three quantities equally.

\textbf{Outer comparison.} By Equation~\eqref{eq:allrows} every fitted pair for $P$ passes all the
row tests for $Q$. The lower endpoint argument of Section~\ref{sec:records} uses just these tests
at good fits, the initial inner ball and monotonicity under contractions. Apply it to $Q$ with
$B_n$ in the moving scale. The initial ball is still inside $Q$ and the starting stage is
independent of the row list. The matrices, their discounts and $D$ are unchanged. We do not need
the fits to minimize the error for $Q$.

\textbf{Inner comparison.} We will use Equation~\eqref{eq:weighted} a second time, replacing the
core indicator by a Gaussian weight. First observe that for a linear function and $\deg q\le 2k$,
\begin{equation}\label{eq:linear}
\lVert (u^{\top} G) q\rVert_2 \le (\sqrt{2k+1}+\sqrt{2k}) \lVert u\rVert \lVert q\rVert_2 .
\end{equation}
Rotate $u$ onto the first axis. Multiplication by that coordinate raises the first normalized
Hermite index $i$ with weight $\sqrt{i+1}$ and lowers it with weight $\sqrt{i}$, by
differentiating the generating function. Within each operation distinct nonzero images are
orthogonal. Adding the two bounds by the triangle inequality gives Equation~\eqref{eq:linear}.

For the inner comparison, introduce the Gaussian weight
\[
g(x)=\exp \left(-\frac{k \lVert S^{-1} x\rVert^2}{2}\right), \quad U=\sqrt{k} S^{-1} A .
\]
In the Gaussian exponent, the weight $g(A G)$ replaces $I$ by $I+U^{\top} U$. Its inverse gives the
covariance of the normalized law, and the determinant gives its mass before normalization,
\[
C=M_g=(I+U^{\top} U)^{-1}, \quad q_g (A)=\sqrt{\det C} .
\]
Since $\frac{x}{1+x^2}\le \frac{1}{2}$ for $x\ge 0$, the singular values give $\lVert U
C\rVert_{\text{op}}\le \frac{1}{2}$. The inscribed ellipsoid gives $\lVert S^{\top} a_i\rVert \le
\lambda_i (z)$. Therefore
\[
\lVert C A^{\top} a_i\rVert \le \frac{\lambda_i(z)}{2 \sqrt{k}} .
\]
By Equation~\eqref{eq:linear} the map $Z=w C G$ is feasible at $z$. Indeed its row multiplier norm
is at most $4 \sqrt{k} w \lVert C A^{\top} a_i\rVert \le 2w^2 \lambda_i (z)$. This is exactly the
comparison in Section~\ref{sec:round} with zero remainder. Consequently
Equation~\eqref{eq:comparison} and Equation~\eqref{eq:weighted} give Equation~\eqref{eq:gain} for
$q_g$ on every poor step.

The initial mass is large enough. Each singular value $s_i$ of $S$ is at most $R_0$ by taking half
differences of points in $P$. With $A_J=4R_0 I$,
\[
q_g (A_J)=\prod_i \frac{s_i}{\sqrt{s_i^2+16k R_0^2}} \ge \frac{\lvert \det S\rvert }{(\sqrt{2k})^d
\det A_J} .
\]
Substituting $V=\lvert \det S\rvert k^{-\frac{d}{2}}$ into Equation~\eqref{eq:account} proves the
other inequality. $\square$

\subsection{A matching obstruction for every row count}\label{sec:sharp}

Fix the original parameters $d,m,p$ and let
\[
H=\lceil\log_2 (m+1)\rceil, \quad W=p+H, \quad l=\left\lceil\log_2
\left(2+\frac{d}{W}\right)\right\rceil.
\]
We consider a procedure that runs the fit one or more times. It may inspect the whole input to
choose each chart, row description, degree and approximate solution. Charge every run for its
explicit coefficient space. Concretely, for a fixed constant $C_0$ require
\begin{equation}\label{eq:space}
\binom{d+3k}{d}\le 2^{C_0 p} L^{C_0}
\end{equation}
in terms of the original input. This cost model charges for an explicit coefficient list. An
implicit representation may use less space.

How the procedure reports the result matters. Allow an upper endpoint $F(D_1,\dots ,D_r)$ that is
nondecreasing in each pulled-back record and positively homogeneous of degree one. Use the same
rule and arity for fixed $d,m,p$ and common ball promises. This includes taking the minimum of
separately calibrated upper bounds. The lower endpoint can be arbitrary.

\begin{papertheorem}[Sharpness of the time tradeoff for these records]\label{thm:obstruction}
For every $d\ge 2$, $m\ge d+1$ and $1\le p\le d$, any such procedure giving valid intervals on all
inputs has worst-case root ratio at least
\[
c \left(1+\sqrt{h \frac{l}{W}}\right), \quad h=\left\lceil\log_2
\left(1+\frac{m}{d}\right)\right\rceil,
\]
where $c>0$ depends only on $C_0$. Section~\ref{sec:budget} attains this bound up to constants.
\end{papertheorem}

\emph{Proof.} It suffices to treat $m\ge 16d$ and $W\le d$. Otherwise $h$ is bounded or $l\le 2$,
and root ratio one suffices for the lower bound.

\textbf{The pair.} Put $b=\left\lfloor\log_2 \left(\frac{m}{d}\right) / 2\right\rfloor$. Partition
the coordinates into blocks of sizes $b\le s<2b$ by merging the remainder into the last full
block. For each block, the row normals are all signed permutations of the unit vector
\[
u_s (t)=\frac{t^2-s+1,2t,\dots ,2t}{t^2+s-1}
\]
with right side one. Take $t=2s$ for the wide body $P_w$ and $t=\lceil\sqrt{s}\rceil$ for the thin
body $P_t$.

In both cases the first entry is positive and distinct from the rest. Thus the number of rows is
the same and at most $\sum_{\text{blocks}} s 2^s \le d 4^b \le m$. Complete each list to exactly
$m$ distinct rows with rational unit normals on the first two coordinates,
\[
\left(\frac{j^2-1}{j^2+1},\frac{2j}{j^2+1},0,\dots ,0\right),
\]
using successive integers $j\ge 2$ and skipping collisions. Every normal exposes its own facet
since at the normal itself all other inequalities are strict. The inner radius is one. Within a
block, averaging the squared row values over signs and permutations gives $\frac{\lVert
x\rVert^2}{s}$ for the block vector $x$. Thus $R_0=d$ works for both bodies. All coefficients have
$O(\log m)$ bits and $\log L=O(\log m)$.

\textbf{The volume gap.} The wide normals have absolute sum at most two, including the padding
rows. Their largest entry before padding is at least $\frac{1}{2}$. The coefficient bounds and the
freedom to choose every sign and permutation yield the inclusions
\[
\left[-\frac{1}{2},\frac{1}{2}\right]^d \subseteq P_w \subseteq [-2,2]^d .
\]
In fact the rows give the exact volume of each unpadded block. Sort the coefficients of its normal
as $c_1\ge \dots \ge c_s\ge 0$ and let $C_j=\sum_{i=1}^j c_i$. In the chamber $x_1\ge \dots \ge
x_s\ge 0$, the strongest row pairs the largest coefficients with the largest coordinates. Put
$x_{s+1}=0$ and $y_j=x_j-x_{j+1}$. This change of variables has determinant one, and the row
becomes
\[
\sum_{j=1}^s C_j y_j\le 1, \quad y_j\ge 0 .
\]
The resulting simplex has volume $\frac{1}{s! \prod_j C_j}$. The $2^s s!$ chambers have disjoint
interiors and equal volume. Summing over them gives
\begin{equation}\label{eq:blockvolume}
\text{block volume} = \frac{2^s}{\prod_{j=1}^s C_j} .
\end{equation}

In a thin block the largest entry is $2\frac{t}{t^2+s-1}\le \frac{1}{\sqrt{s-1}}$. Since the
normal has unit length, $C_s\ge \sqrt{s-1}$. The average of its first $j$ entries is at least the
average of all $s$, so $C_j\ge j \frac{C_s}{s}$. By Equation~\eqref{eq:blockvolume} and $s! \ge
\left(\frac{s}{e}\right)^s$, the volume root is at most $2\frac{e}{C_s}\le
2\sqrt{2}\frac{e}{\sqrt{b}}$. Multiplying blocks and imposing the padding rows preserves the upper
bound.

Apply Proposition~\ref{prop:bounds} to the outer cube for the wide body and to the inner unit ball
for the thin one. For any two runs we get, with an absolute constant $C$,
\[
\left(\frac{D_w}{\lvert P_w\rvert }\right)^{\frac{1}{d}}\le C, \quad \left(\frac{D_t}{\lvert
P_t\rvert }\right)^{\frac{1}{d}}\ge \frac{\sqrt{\frac{b}{k}}}{24 \sqrt{2}e} ,
\]
where $k$ is the degree chosen on the thin body. The cube comparison uses only its $2d$ rows,
regardless of the run’s row count.

\textbf{What degree can the budget afford?} Put $x=3k$. On these inputs Equation~\eqref{eq:space}
gives $\log_2 N=O(W)$. Expanding the binomial coefficient in two ways gives
\[
N\ge \left(1+\frac{x}{d}\right)^d, \quad N\ge \left(1+\frac{d}{x}\right)^x .
\]
The first bound implies $x\le d\left(2^{O\left(\frac{W}{d}\right)}-1\right)=O(W)$ since $W\le d$.
Use this in the second bound to get $x l=O(W)$. Since $b$ is of order $h$, every thin record
divided by its volume exceeds every wide record divided by its volume by a factor of at least
$\left(c' \sqrt{h \frac{l}{W}}\right)^d$.

Apply monotonicity and homogeneity to the two lists of normalized records. The wide upper endpoint
divided by its volume is at least one. Hence the thin upper endpoint divided by its volume is at
least this same factor. Its lower endpoint cannot exceed its volume. Combining with the trivial
root ratio one proves Theorem~\ref{thm:obstruction}. $\square$

\subsection{Can even the fitted maps agree?}\label{sec:matched}

At the polynomial-time choice $p=1$, two bodies with different volumes admit a run with the
same fitted maps at every step. Other choices of approximate solutions may distinguish the
bodies.

Use the same block normals as above with $4^b$ equal blocks of size $b$, without padding. Then
$d=b 4^b$, $m=d 2^b$, and the volume roots differ by a factor at least $\frac{\sqrt{b}}{2
\sqrt{2}e}$. Here $W=3b+O(\log b)$ and $l=2b+O(1)$, so Equation~\eqref{eq:degree} gives $k=2$ for
all sufficiently large $b$. An odd map of degree at most two is linear. At a scalar shape $A=a I$,
the optimal map is unique and must commute with all coordinate sign changes, within-block
permutations and block permutations. Indeed conjugating the fit by any of these symmetries
preserves feasibility and error. The signs force a diagonal matrix and the permutations make all
diagonal entries equal. Averaging the centers gives zero. The optimal map therefore has the form
$Y(G)=x G$.

For a scalar fit at zero the row test depends only on the length of the normal, by rotation
invariance. The two lists give exactly the same feasible scalars and the same objective
$d(1-x)^2$. The feasible scalars in $[0,1]$ form a closed interval starting at zero. Its right
endpoint minimizes the objective over all feasible scalars.

Bisect $[0,1]$ using the rational matrix tests of Section~\ref{sec:implementation}. Exact
symmetric elimination decides feasibility. After $O(j+\log d)$ bisections the feasible endpoint is
within $\delta^2 / (2d)$ of the optimum, so the objective error is at most $\delta^2$. Each poor
step then gives $F=\frac{I}{d}$ after rounding, so the next shape is again scalar. By induction, a
permitted rational run on each input produces the same fitted maps, decisions and records at every
step.

An interval based only on the common fit history and valid for both inputs must have root ratio
$\Omega (\sqrt{\log d})$. For these unpadded inputs, Equation~\eqref{eq:blockvolume} computes both
volumes exactly from their row coefficients, even when the entire fit history agrees. The
remaining question is how to use that geometric information to obtain a deterministic relative
approximation for every input.

\section*{AI disclosure}
The author selected the problem and guided the research. Google Gemini assisted with exploration.
\mbox{OpenAI Codex} developed the mathematical arguments and wrote the manuscript, code, and Lean proof
of Theorem~\ref{thm:main}. Independent human review is pending.

\bibliographystyle{alphaurl}
\bibliography{references}
\end{document}